\documentclass[letterpaper, journal]{IEEEtran}
\usepackage{amsmath,amsfonts}
\usepackage{algorithmic}
\usepackage{algorithm}
\usepackage{array}
\usepackage[caption=false,font=normalsize,labelfont=sf,textfont=sf]{subfig}
\usepackage{textcomp}
\usepackage{stfloats}
\usepackage{bm} 
\usepackage{url}
\usepackage{verbatim}
\usepackage{graphicx}
\usepackage{cite}
\usepackage[colorlinks=true,
            linkcolor=blue,
            citecolor=blue,
            urlcolor=blue,
            pdfborder={0 0 0}]{hyperref}

\usepackage{orcidlink}
\usepackage{hyperref}
\begin{document}

\title{QSVM-MHTK: Quantum Support Vector Machine with Multi-Scale Hierarchical Tree-Structured Kernel}

\author{
Dongmei Wei,
Ke Lin, 
Yirui Chen, 
Hanxiu Xu, 
Yifeng Xu, 
Jiaying Wu,
Jia Luo, \\
Muhammet Deveci, 
Shuifei Zeng, 
and~Lei Shi

\thanks{This work is supported by Basic Research Program Youth Project of Lianyungang, China (Grant No. JCYJ2523), and Haizhou Bay Talent Innovation Program of Jiangsu Ocean University (Grant No. KQ25062). \emph{(Corresponding author: Lei Shi.)}}

\thanks{Dongmei Wei, Ke Lin, Yirui Chen, Hanxiu Xu, Yifeng Xu, and Jiaying Wu are with the School of Computer Engineering, Jiangsu Ocean University, Lianyungang 222005, China. 

Jia Luo is with the Interdisciplinary Faculty of Science and Engineering, Shimane University, Shimane, 690-8504, Japan.

Muhammet Deveci is with the Department of Industrial Engineering, Turkish Naval Academy, National Defence University, 34942 Tuzla, Istanbul, Türkiye.

Shuifei Zeng is with the Qingdao Haier Refrigerator Co., Ltd., China. 

Lei Shi is with the State Key Laboratory of Media Convergence and Communication, Communication University of China, China (e-mail:\href{mailto:leiky_shi@cuc.edu.cn}{\textcolor{black}{\nolinkurl{leiky_shi@cuc.edu.cn}}}}
}

\maketitle

\begin{abstract}
Image classification poses increasing challenges to the hierarchical representation of features. Owing to the single-kernel architectures, the classical support vector machine struggles to effectively capture the multi-scale hierarchical features in images. The Quantum Support Vector Machine (QSVM) suffers from insufficient quantum kernel expressiveness and excessive circuit depth, limiting its computational efficiency and practicality on Noisy Intermediate-Scale Quantum (NISQ) devices. In this paper, we propose a Quantum Support Vector Machine with Multi-scale Hierarchical Tree-structured Kernel (QSVM-MHTK). To improve the ability to capture features in complex images, we construct MHTK by designing the tree depths that match feature scales and employing the bottom-up recursive fusion strategy. Meanwhile, we present a binary-tree entanglement circuit that significantly reduces the time complexity of quantum gate operations, thereby improving computational efficiency. Furthermore, our model requires only 8 qubits, making it highly compatible with NISQ hardware. Experimental results on three benchmark datasets show that our model outperforms the existing comparable models by 1.1\%–10.4\%, 5.1\%–16.7\%, and 2.0\%–62.8\% in test accuracy, and improves the computational efficiency over the typical quantum kernel methods by 21.1\%–48.1\%, 20.6\%–47.7\%, and 21.1\%–61.1\%. Our work paves the way for practical QSVM deployment on NISQ devices and offers new insights into kernel methods in hybrid quantum-classical frameworks. 
\end{abstract}


\section{Introduction}

\IEEEPARstart{I}{mage} classification is a core task in computer vision and requires the increasingly powerful capabilities of feature representation. As a fundamental supervised learning algorithm, Support Vector Machine (SVM) relies on the quality of input features for its classification performance~\cite{hofmann2008kernel}. Recently, Transformer architectures have been extended from Natural Language Processing (NLP) to computer vision. The Vision Transformer (ViT) models long-range dependencies with global self-attention mechanism and performs better than Convolutional Neural Networks (CNNs) on multiple benchmark tasks~\cite{dosovitskiyimage}. The deep stacked encoder architecture in ViT provides an important reference for the design of vision models and stands to improve performance on complex image classification~\cite{liu2021swin}.

Quantum Computing (QC) has been demonstrated to possess the potential to outperform classical methods on specific tasks. In the Noisy Intermediate-Scale Quantum (NISQ) era, QC is constrained by both qubit resources and gate noise~\cite{preskill2018quantum}. Meanwhile, quantum algorithms such as Variational Quantum Circuits (VQCs) serve as critical technologies for the developments of Quantum Machine Learning (QML)~\cite{cerezo2021variational}. Nowadays, QML has attained important results in fields including image classification and NLP~\cite{komal2026qucnet}. Hybrid Quantum-Classical Models (HQCMs) that blend quantum circuits with classical neural network architectures retain the representational advantages of quantum feature spaces and simultaneously enhance the trainability and scalability of models, thereby presenting new approaches to high-performance machine learning systems~\cite{wang2026quantum}.

HQCMs show great prospects in image classification, but the practical applications of Quantum Support Vector Machine (QSVM) are still limited by the expressiveness of kernel functions and noise in quantum circuits~\cite{agliardi2026mitigating}. Single-structure kernels based on fixed quantum feature mappings are commonly employed in QSVM models, which struggle to capture the hierarchical information in images from local texture to global semantics~\cite{kempkes2026double}. Existing methods mainly depend on linear entanglement topologies, where circuit depth and the number of CNOT gates increase notably with growing qubit counts, thus exacerbating noise accumulation~\cite{qi2026tensorhyper}. The above issues highlight the trade-off between shallow circuits that suppress noise but limit expressiveness, and deep circuits that enhance expressiveness but are susceptible to noise interference. Therefore, the challenges for practical QSVM applications in the NISQ era center on integrating multi-scale features into the kernel functions and developing lightweight quantum circuits.

In this paper, we propose a Quantum Support Vector Machine with Multi-scale Hierarchical Tree-structured Kernel (QSVM-MHTK). In the classical module of the hybrid kernel, we design tree depths that match the feature scales and adopt the bottom-up recursive fusion strategy for significantly enhancing the ability to capture hierarchical image features, where Euclidean, cosine, and Manhattan distances are optimally combined to construct tree-structured kernels. Furthermore, we employ adaptive weighting based on variance analysis of three tree-structured kernel functions across 16, 32, and 64 dimensions to balance local features with global contextual information. In the quantum module, inspired by Tree Tensor Network (TTN) topology, we restructure linear CNOT into a binary-tree entanglement structure, which substantially reduces the time complexity of quantum gate operations. Finally, we construct a hybrid kernel by combining the MHTK and Quantum Kernel (QK) functions with weighted averaging, thereby effectively improving image classification performance, reducing quantum noise accumulation, and achieving high compatibility between the model and NISQ devices. The main contributions are summarized as follows.

\begin{enumerate}
    \item We propose MHTK by designing a tree-depth method to match the feature scales and adopting the bottom-up recursive fusion strategy, which significantly enhances the ability to hierarchically represent multi-granularity features in images.
    \item We develop a lightweight binary-tree entanglement circuit based on TTN topology to effectively reduce the time complexity of quantum gate operations.
    \item We demonstrate QSVM-MHTK offers greater practicalities and efficiencies on NISQ devices, where our model with only 8 qubits outperforms mainstream models in both classification accuracies and computational efficiencies.
\end{enumerate}

The remainder of this paper is organized as follows. 
Section~\ref{sec:related} reviews the related work. 
Section~\ref{sec:method} details the design process for QSVM-MHTK.
Section~\ref{sec:experiments} describes the experimental setup, results, and comparative analysis. 
Section~\ref{sec:conclusion} concludes this paper.

\section{Related Work}\label{sec:related}

\subsection{Multi-Scale and Hierarchical Kernel Methods}

Kernel methods provide critical mechanisms for extending SVM from linear to nonlinear models. Kernel functions that satisfy the Mercer condition~\cite{mercer1909functions} implicitly map the samples from low- to high-dimensional feature space, where a linear decision surface is constructed. However, conventional kernel methods such as linear kernel~\cite{cortes1995support} and radial basis function kernel~\cite{boser1992training} employ single and fixed kernel functions, which struggle to acquire structural information at different levels of granularity from the data. Therefore, Multiple Kernel Learning (MKL) achieves the fusion and adaptation of source features by combining multiple base kernel functions~\cite{lanckriet2004learning}. G\"{o}nen et al.~\cite{gonen2011multiple} reviewed the MKL methods from the perspectives of functional forms, learning methods, and objective functions.

Multi-scale Kernels (MSKs) are widely adopted strategies in MKL that utilize kernels at different scales to capture features in varying granularities~\cite{bucak2013multiple}. Chapelle et al.~\cite{chapelle2002choosing} addressed the selection of multi-parameter kernel functions in SVM, which lays the foundation for multi-scale parameter optimization. Chen et al.~\cite{chen2020efficient} proposed geometrically adaptive techniques for multi-scale Gaussian kernel SVM classification, where MSKs are constructed with different bandwidths to adapt to the heterogeneous scales of the data. Typical criteria for combinating weight optimizations in MSKs include kernel alignment~\cite{wang2015overview} and kernel polarization~\cite{baram2005learning}, which guide weight learning by measuring the similarity between kernel matrices and ideal target matrices.

Hierarchical kernel methods further explore the internal structure of feature space. Hierarchical Multiple Kernel Clustering (HMKC) extracts sample features from high-dimensional spaces layer by layer to preserve effective information~\cite{liu2021hierarchical}. Deep Multiple Kernel Learning (DMKL) represents kernel functions as multi-layer networks to enhance feature representation~\cite{strobl2013deep}. Chen et al.~\cite{chen2017hierarchically} proposed a kernel construction method based on hierarchical data partitioning to reduce the computational complexity. Huang et al.~\cite{huang2023hierarchical} analyzed the construction of hierarchical kernels and the properties of their Reproducing Kernel Hilbert Spaces (RKHSs)~\cite{scholkopf2018learning}, showing that the expressive power of hierarchical kernels increases with the number of levels. Therefore, we design MHTK to simultaneously and efficiently capture both multi-scale features and hierarchical structure of the data.

\subsection{Quantum Support Vector Machine}

Rebentrost et al.~\cite{rebentrost2014quantum} proposed QSVM for solving the SVM dual problem by leveraging Harrow-Hassidim-Lloyd algorithm~\cite{harrow2009quantum}. This method could theoretically achieve exponential speedup, but it is dependent on fault-tolerant QC and difficult to be implemented on NISQ hardware~\cite{marfany2024identifying}. Schuld et al.~\cite{schuld2019quantum} established a strict mathematical equivalence between quantum feature maps and classical kernel methods, and proved that QK functions can be embedded into the RKHS framework. Havl{\'i}{\v{c}}ek et al.~\cite{havlivcek2019supervised} developed a Quantum Kernel Estimator (QKE) by encoding classical data into quantum states with parameterized quantum feature maps~\cite{benedetti2019parameterized} and estimating the transition probabilities on a quantum processor. The experimental validations of QK methods on IBM superconducting quantum devices have been achieved, advancing QSVM from a theoretical concept to the stage of practical application in NISQ~\cite{cerezo2022challenges}.

Recent work has explored the integrations of classical preprocessing strategies with QK methods. Cajas Ord{\~o}{\~n}ez et al.~\cite{ordonez2025embedding} presented an embedding-aware hybrid quantum-classical architecture, which employs a pre-trained ViT for feature extraction to effectively reduce the dimensionality for quantum encoding. Meanwhile, Principal Component Analysis (PCA)~\cite{jolliffe2025principal}, Linear Discriminant Analysis (LDA)~\cite{zhao2024linear}, and Kernel PCA~\cite{marukatat2023tutorial} have become the mainstream strategies for reducing data dimensionality and minimizing qubit requirements, among which PCA is preferred for its optimality in terms of linear reconstruction error~\cite{mancilla2022preprocessing}. However, these approaches only optimize the quality of inputs for QK functions that still depend on fixed-structure feature mappings~\cite{agliardi2026mitigating}. Therefore, we propose an adaptive weighted fusion of the MHTK and QK functions for enhancing the hierarchical representation capabilities of the kernel functions.

\subsection{Lightweight Quantum Circuit for NISQ Devices}

In the NISQ era, QC is constrained by qubit resources and hardware noise. Preskill~\cite{preskill2018quantum} pointed out that without comprehensive quantum error correction, the shallow circuit depths and limited numbers of two-qubit gates are required to mitigate the cumulative effects of decoherence and gate operation noise~\cite{bharti2022noisy}. Kandala et al.~\cite{kandala2017hardware} devised the Hardware-Efficient Ansatz (HEA), which optimizes the distribution of single- and two-qubit gates based on the actual connection topology within hardware to effectively reduce the circuit depth~\cite{khatri2019quantum}. However, the linear entanglement topology within HEA causes the number of CNOT gates to grow linearly with the number of qubits, thereby leading to the phenomenon of barren plateaus~\cite{sack2022avoiding}.

Hierarchical quantum circuits with tree or layered structures have demonstrated significant advantages in reducing circuit depth and improving resource efficiency on NISQ devices~\cite{huggins2019towards}. Grant et al.~\cite{grant2018hierarchical} proposed hierarchical quantum classifiers and validated their advantages in resource efficiency, which provide insights for the designs of hierarchical quantum circuits. Cong et al.~\cite{cong2019quantum} proposed Quantum Convolutional Neural Networks (QCNNs) with alternating convolutional and pooling layers, and thus achieved logarithmic circuit depth with the number of qubits. The TTN organizes entanglement into a binary-tree structure and reduces the circuit depth from linear to logarithmic complexity~\cite{malz2024preparation}. Harada et al.~\cite{harada2025tensor} applied TTN to generative models, where the tree structure is optimized to capture the intrinsic correlations in the data. Sugawara et al.~\cite{sugawara2025embedding} embedded TTN into shallow quantum circuits, enhancing model stability while maintaining expressive power. Based on TTN topology, we develop a binary-tree entanglement circuit to encode hierarchical features in a lightweight circuit and balance noise accumulation and expressiveness in NISQ devices.

\section{Methodology}\label{sec:method}

\begin{figure*}[!t]
\centering
\includegraphics[width=\textwidth]{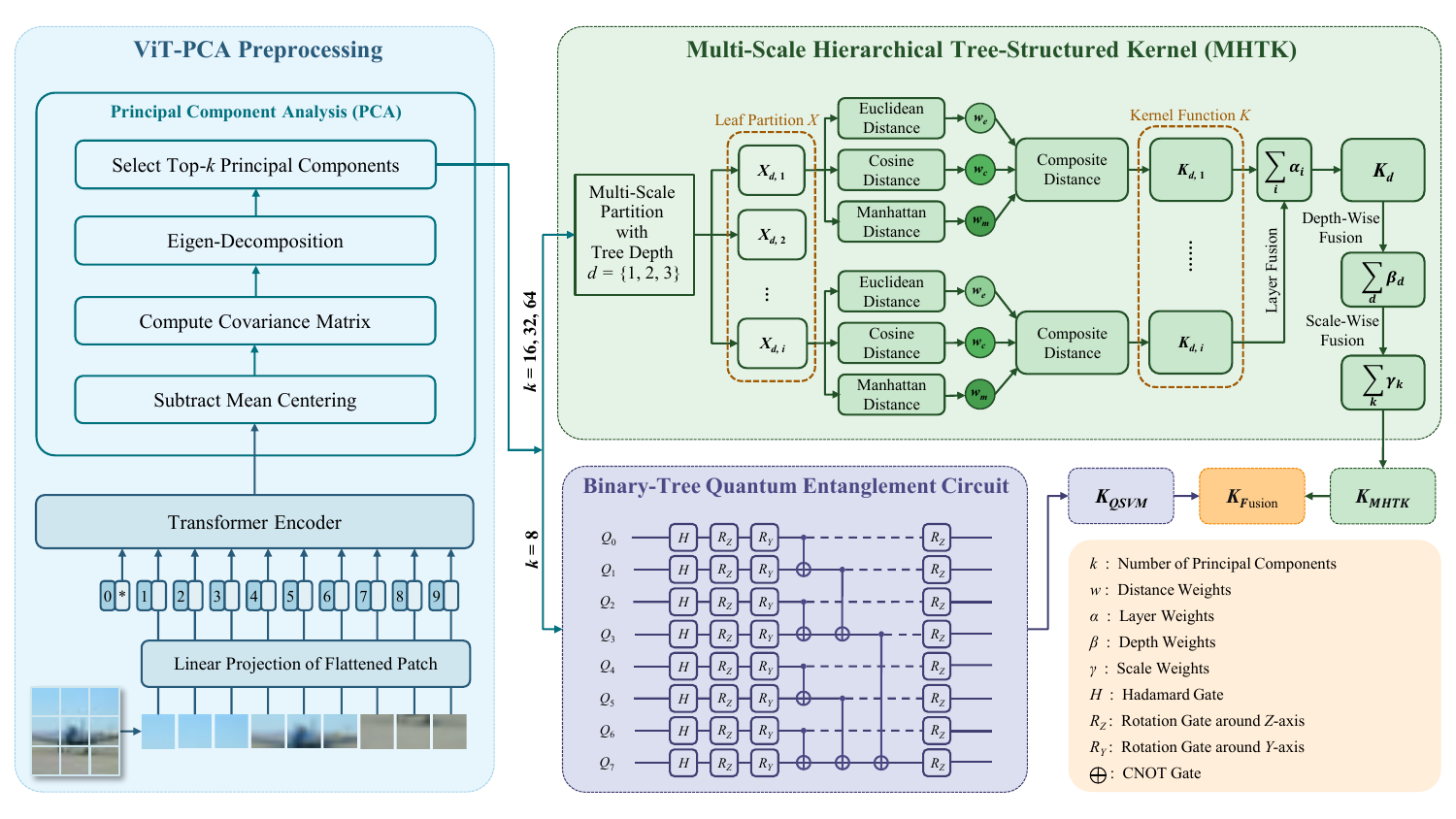}
\caption{The overall architecture of Quantum Support Vector Machine with Multi-scale Hierarchical Tree-structured Kernel (QSVM-MHTK). The left panel shows the ViT-PCA preprocessing module, which extracts discriminative low-dimensional features through image patch flattening, Transformer encoding, and principal component analysis. The upper-right panel illustrates the MHTK, which constructs multi-scale kernel representations via leaf partition, composite distance metrics, depth-wise fusion, and scale-wise fusion. The lower-right panel presents the binary-tree quantum entanglement circuit, which employs TTN topology to encode features into quantum states with reduced circuit depth. The MHTK and QK functions are fused to form the hybrid kernel.}
\label{fig:architecture}
\end{figure*}

The QSVM-MHTK is composed of three main components: ViT-PCA preprocessing, MHTK, and binary-tree quantum entanglement circuit, whose architecture is depicted in Fig.~\ref{fig:architecture}. The input image is first processed by ViT-PCA to extract discriminative low-dimensional features. These features are then fed into MHTK to generate multi-scale hierarchical kernel representations through recursive fusion. Simultaneously, the preprocessed features are encoded into quantum states and processed by the binary-tree quantum entanglement circuit to produce QK representations. Finally, the MHTK and QK functions are fused as a hybrid kernel by a weighted average, which is then input into the SVM classifier for image classification.

\subsection{MHTK Design}

MHTK follows a five-step construction process consisting of multi-scale partitioning, composite distance metrics, hierarchical fusion, deep fusion, and scale fusion. Through the tree-structured decomposition, MHTK achieves multi-scale feature representation ranging from local details to global contexts.

\textbf{Multi-scale feature partitioning} Given input data $\bm{X} \in \mathbb{R}^{N \times k}$ ($N$ input instances with $k$-dimensional features), the features are recursively partitioned into leaf nodes across tree depths $d \in \{1,2,3\}$. At depth $d$, there are $2^{d-1}$ partitions, each of dimension $k/2^{d-1}$. The $i$-th leaf partition at depth $d$ is denoted as $\bm{X}_{d,i} \in \mathbb{R}^{N \times (k/2^{d-1})}$. This hierarchical design enables shallow layers (small $d$) to capture global features and deep layers (large $d$) to focus on local details. For instance, when $k=64$, $d=1$ corresponds to a single 64-dimensional partition for global features; $d=2$ yields two 32-dimensional partitions for mid-level features; $d=3$ produces four 16-dimensional partitions for local features. The exponentially decreasing partition strategy aligns with the scale-pyramid property of image features, which ensures that each layer retains sufficient feature dimensions to achieve discriminative representations and avoids the dilution of local structures caused by excessive dimensionality.

\textbf{Composite distance metric} For sample pairs $\bm{x}_p, \bm{x}_q$ within each leaf partition, a composite distance is constructed by fusing Euclidean distance $d_e$, cosine distance $d_c$, and Manhattan distance $d_m$:
\begin{equation}
\label{eq:composite_distance}
\begin{split}
\bm{D}_{comp}(\bm{x}_{p}, \bm{x}_{q}) = 
& \bm{w}_{e} \cdot d_{e}(\bm{x}_{p}, \bm{x}_{q}) + \bm{w}_{c} \cdot d_{c}(\bm{x}_{p}, \bm{x}_{q}) \\
& + \bm{w}_{m} \cdot d_{m}(\bm{x}_{p}, \bm{x}_{q}).
\end{split}
\end{equation}

The three distance metrics have complementary geometric properties. Euclidean distance is sensitive to absolute magnitudes and is suitable for measuring differences in magnitude. Cosine distance ignores vector norms and emphasizes directional similarity, which is appropriate for shape features. Manhattan distance is robust to outliers and is suitable for sparse features. The weights $[\bm{w}_e, \bm{w}_c, \bm{w}_m]$ are determined via distance mean normalization:
\begin{equation}
\label{eq:weight_normalization}
\bm{w}_i = \frac{\tilde{\bm{w}}_i / \mu_i}{\sum_{j } (\tilde{\bm{w}}_j / \mu_j)}, j\in \{e,c,m\},
\end{equation}
where $\mu_i$ is the global mean of the corresponding distance, and the initial weights are $\tilde{\bm{w}} = [0.5, 0.3, 0.2]$. This normalization mechanism assigns higher weights to more discriminative distance metrics, thereby enhancing the adaptability of kernel functions to heterogeneous features.

\textbf{Layer fusion} Based on the composite distance, the layer kernel matrix for each leaf partition is constructed as:
\begin{equation}
\label{eq:layer_kernel}
\bm{K}_{d,i} = \textit{exp}\left(-{\lambda} \cdot \bm{D}_{comp}^2\right),
\end{equation}
where ${\lambda}$ is the kernel width parameter optimized via grid search to capture kernel scale features across different datasets. This exponential mapping satisfies the Mercer condition and ensures that the kernel matrix is positive definite for SVM optimization. Subsequently, layer weights are assigned according to variance:
\begin{equation}
\label{eq:layer_weight}
\alpha_i = \frac{\text{Var}(\bm{K}_{d,i})}{\sum_{i'} \text{Var}(\bm{K}_{d,i'})},
\end{equation}
in which a larger variance indicates stronger discriminability of the partition. The final kernel matrix at depth $d$ is obtained by weighted fusion of layer-wise kernels:
\begin{equation}
\label{eq:intra_depth}
\bm{K}_d = \sum_{i} \alpha_i \cdot \bm{K}_{d,i}.
\end{equation}

The layer fusion aggregates information across multiple leaf partitions at the same depth, which allows the kernel matrix to retain local structural discriminability and suppresses interference from noisy partitions through weighted fusion.

\textbf{Depth-wise fusion} After layer fusion, kernel matrices from different depths are further integrated. Depth weights are computed via mean normalization:
\begin{equation}
\label{eq:depth_weight}
\beta_d = \frac{\tilde{\beta}_d / \bar{\bm{K}}_d}{\sum_{d'} (\tilde{\beta}_{d'} / \bar{\bm{K}}_{d'})},
\end{equation}
where $\bar{\bm{K}}_d$ is the mean of the kernel matrix at depth $d$, and the initial weights are $\tilde{\beta} = [0.4, 0.3, 0.3]$. Mean normalization ensures that depths with more reasonable distributions in the kernel matrix receive higher fusion weights and prevents any single depth from dominating due to excessive numerical ranges. The single-scale tree-structured kernel is obtained via cross-depth weighted fusion:
\begin{equation}
\label{eq:cross_depth}
\bm{K}_{tree} = \sum_{d} \beta_d \cdot \bm{K}_d.
\end{equation}

The depth-wise fusion integrates hierarchical information from local to global scales, endowing the tree kernel with both fine-grained discrimination capabilities and coarse-grained generalization capabilities.

\textbf{Scale-wise fusion} When the input contains multiple feature scales $k \in \{16, 32, 64\}$, the above processes are performed independently for each scale, which yield three single-scale tree kernels $\{\bm{K}_{tree}^{(16)}, \bm{K}_{tree}^{(32)}, \bm{K}_{tree}^{(64)}\}$. The scale weights $\gamma_k$ are then calculated by mean normalization:
\begin{equation}
\label{eq:scale_weight}
\gamma_k = \frac{\tilde{\gamma}_k / \bar{\bm{K}}_{tree}^{(k)}}{\sum_{k'} (\tilde{\gamma}_{k'} / \bar{\bm{K}}_{tree}^{(k')})},
\end{equation}
where $\bar{\bm{K}}_{tree}^{(k)}$ is the mean of the tree kernel at scale $k$, and the initial weights are $\tilde{\gamma} = [0.4, 0.3, 0.3]$. The final MHTK matrix is obtained through a scale-wise weighted average:
\begin{equation}
\label{eq:mhtk}
\bm{K}_{MHTK} = \sum_{k} \gamma_k \cdot \bm{K}_{tree}^{(k)}.
\end{equation}

The above operations enable MHTK to simultaneously capture the multi-scale features and hierarchical structure of data. Unlike the simple weighted summation employed in classical MKL, MHTK achieves structured decomposition of the feature space through tree-structured recursive partitioning, and screens discriminative information by variance-adaptive weights, providing rich classical feature representations for subsequent fusion with QK.

The complete construction procedure of MHTK is summarized in Algorithm~\ref{alg:mhtk}.

\begin{algorithm}[!t]
\caption{MHTK Construction Procedure}
\label{alg:mhtk}
\textbf{Input:} $\bm{X} \in \mathbb{R}^{N \times k}$, $\mathcal{D}_{set} = \{1,2,3\}$, $\tilde{\beta} = [0.4,0.3,0.3]$\\
\textbf{Output:} $\bm{K}_{MHTK}$
\begin{algorithmic}[1]
\STATE Initialize $\bm{K}_{MHTK} \leftarrow \emptyset$
\FOR{$k \in \{16, 32, 64\}$}
    \FOR{each depth $d \in \mathcal{D}_{set}$}
        \STATE $\text{partition\_num} \leftarrow 2^{d-1}$
        \STATE $\text{partition\_dim} \leftarrow k // \text{partition\_num}$
        \FOR{$i = 1$ \textbf{to} $\text{partition\_num}$}
            \STATE $\bm{X}_{d,i} \leftarrow$ extract $i$-th partition from $\bm{X}_k$
            \STATE Compute composite distance $\bm{D}_{comp}$ by Eq.~\eqref{eq:composite_distance}
            \STATE $\bm{K}_{d,i} \leftarrow \textit{exp}(-\lambda \cdot \bm{D}_{comp}^2)$
        \ENDFOR
        \STATE Compute layer weights $\alpha$ by Eq.~\eqref{eq:layer_weight}
        \STATE $\bm{K}_d \leftarrow \sum_i \alpha_i \bm{K}_{d,i}$
    \ENDFOR
    \STATE Compute depth weights $\beta$ by Eq.~\eqref{eq:depth_weight}
    \STATE $\bm{K}_{tree}^{(k)} \leftarrow \sum_d \beta_d \bm{K}_d$
\ENDFOR
\STATE Compute scale weights $\gamma$ by Eq.~\eqref{eq:scale_weight}
\STATE $\bm{K}_{MHTK} \leftarrow \sum_k \gamma_k \bm{K}_{tree}^{(k)}$
\RETURN $\bm{K}_{MHTK}$
\end{algorithmic}
\end{algorithm}

\subsection{Binary-Tree Entanglement Circuit Design}
\label{sec:circuit}

For an 8-qubit system, we design a three-layer binary tree entanglement topology, denoted as $\mathcal{C}_{tree}$, which can replace the traditional linear entanglement structure. Existing QKE frameworks primarily adopt linear topologies based on cascaded CNOT$(i,i+1)$ gates, whose circuit depth grows linearly with the number of qubits. Furthermore, long-range entanglement requires propagating through intermediate qubits layer by layer, which significantly increases the number of serial steps and limits quantum parallelism. To overcome these limitations, we reconstruct serial entanglement into a binary-tree entanglement structure based on TTN topology, reducing the circuit depth from linear to logarithmic complexity.

This circuit consists of an initialization layer, a local encoding layer, a binary tree entanglement layer, and a final rotation layer. These layers work together to achieve the nonlinear mapping from classical features to quantum states.

To prepare the initial state, a Hadamard gate is applied to every qubit independently. 
The resulting tensor-product operation across the 8-qubit register reads:
\begin{equation}\label{eq:cinit}
\mathcal{C}_{init} = \bigotimes_{q=0}^{7} H^{(q)} = H^{\otimes 8},
\end{equation}
where the reference state $|0\rangle^{\otimes 8}$ is transformed into a uniform superposition state, which provides symmetrically distributed quantum resources for subsequent feature encoding.

Next, a cascaded pair of rotations $R_{z}(\theta_{q})R_{y}(\theta_{q})$ is applied to the $q$-th qubit to encode the 8-dimensional classical feature vector $\boldsymbol{\theta}=[\theta_{0},\theta_{1},\ldots,\theta_{7}]^{\mathsf{T}}$ into a quantum state. 
Taking the tensor product across all 8 qubits yields the local encoding layer:
\begin{equation}\label{eq:cencode}
\mathcal{C}_{encode} = \bigotimes_{q=0}^{7} \bigl[ R_{z}(\theta_{q}) R_{y}(\theta_{q}) \bigr]^{(q)}.
\end{equation}

This layer implements product-state encoding, which assigns nonlinear mappings of classical features to the local degrees of freedom of each qubit and maintains uncorrelatedness among the qubits, thereby providing an initial state basis for building correlations in the subsequent entanglement layer.

Based on the above analysis, the binary-tree entanglement layer is constructed through three stages of parallel CNOT operations to realize tree-structured hierarchical entanglement. 
The overall unitary operation of the three-stage CNOT operations is expressed as
\begin{equation}\label{eq:centangle}
\begin{split}
\mathcal{C}_{entangle} &= \mathcal{U}_{CNOT}^{(3)} \cdot \mathcal{U}_{CNOT}^{(2)} \cdot \mathcal{U}_{CNOT}^{(1)}, \\
\mathcal{U}_{CNOT}^{(1)} &= \bigotimes_{i=0}^{3}CNOT(2i,2i+1), \\
\mathcal{U}_{CNOT}^{(2)} &= CNOT(1,3)\otimes{CNOT}(5,7), \\
\mathcal{U}_{CNOT}^{(3)} &= CNOT(3,7),
\end{split}
\end{equation}
where $\mathcal{U}_{CNOT}^{(l)}$ denotes the parallel CNOT gate set at stage $l=1,2,3$, respectively. Compared with the linear topology $\prod_{i=0}^{6}$CNOT$(i,i+1)$, the binary-tree structure reduces the maximum entanglement path length from $7$ to $3$, and decreases the depth by $36\%$, which optimizes the serial time complexity of quantum gate operations.

Finally, an $R_{z}(\theta_{q})$ rotation is applied to the $q$-th qubit. 
Taking the tensor product across all eight qubits yields the final rotation layer:
\begin{equation}\label{eq:cfinal}
\mathcal{C}_{final} = \bigotimes_{q=0}^{7} R_{z}(\theta_{q})^{(q)}.
\end{equation}

We cascade the above layers according to the execution order in the quantum circuit to obtain the complete quantum state transition of the binary tree entanglement circuit:
\begin{equation}\label{eq:psi}
|\bm{\psi}(\bm{x})\rangle = \mathcal{C}_{final} \cdot \mathcal{C}_{entangle} \cdot \mathcal{C}_{encode} \cdot \mathcal{C}_{init}\, |0\rangle^{\otimes 8}.
\end{equation}

Compared to linear entanglement topologies, the tree-like entanglement structure in Eq.~\eqref{eq:centangle} reduces the number of long-range entanglement walks to some extent, thereby enhancing the parallelism of quantum computing.

Given two samples $\bm{x}_{i}$ and $\bm{x}_{j}$, the QK matrix element is defined as the fidelity between their corresponding encoded quantum states. For $N$ samples, the final QK matrix is assembled as:
\begin{equation}\label{eq:kquantum-full}
\bm{K}_{QSVM} = \Bigl[ \bigl|\langle\bm{\psi}(\bm{x}_{i})|\bm{\psi}(\bm{x}_{j})\rangle\bigr|^{2} \Bigr]_{i,j=1}^{N},
\end{equation}
which is subsequently fused with the MHTK through weighted averaging to form the hybrid kernel for SVM classification.

\subsection{Quantum-Classical Kernel Fusion}
\label{sec:fusion}

The QK can capture high-dimensional correlations that are difficult to handle using classical methods, and MHTK provides stable geometric similarity. Therefore, we adopt a convex fusion strategy.

Given $\bm{K}_{QSVM} \in \mathbb{R}^{N \times N}$ and $\bm{K}_{MHTK} \in \mathbb{R}^{N \times N}$ that represent the QK matrix and the MHTK matrix, respectively. The fusion kernel is defined as:
\begin{equation}\label{eq:kfusion}
\bm{K}_{Fusion} = \mu \bm{K}_{QSVM} + \nu \bm{K}_{MHTK},
\end{equation}
where $\mu, \nu \in [0,1]$ satisfy the normalization constraint $\mu + \nu = 1$. Given that both $\bm{K}_{QSVM}$ and $\bm{K}_{MHTK}$ are Mercer kernels, their convex combination preserves positive semi-definiteness.

Weight optimization proceeds hierarchically. First, the classical distance-metric weights $\{w_{e}, w_{c}, w_{m}\}$ are tuned via grid search to maximize validation accuracy. Given the SVM decision function:
\begin{equation}\label{eq:svm_decision}
f(\bm{x}) = \operatorname{\textit{sgn}}\Bigl( \sum_{j=1}^{n} \alpha_{j}^{*} y_{j} K(\bm{x}_{j}, \bm{x}) + b^{*} \Bigr),
\end{equation}
the objective is:
\begin{equation}\label{eq:opt_classical}
\max_{\{w_{e},w_{c},w_{m}\}} \; \frac{1}{|\mathcal{V}|} \sum_{i \in \mathcal{V}} \bm{I}\Bigl( f_{MHTK}(\bm{x}_{i}) = y_{i} \Bigr),
\end{equation}
where $\mathcal{V}$ indexes the validation set and $f_{MHTK}$ denotes the classifier employing $\bm{K}_{MHTK}$.

Then, the fusion weights $(\mu, \nu)$ are optimized by stratified $k$-fold cross-validation. After substituting Eq.~\eqref{eq:kfusion} into Eq.~\eqref{eq:svm_decision}, the objective becomes:
\begin{equation}\label{eq:opt_fusion}
\max_{\mu,\nu} \; \frac{1}{k} \sum_{i=1}^{k} \Bigl[ \frac{1}{|\mathcal{T}_{test}^{(i)}|} \sum_{p \in \mathcal{T}_{test}^{(i)}} \bm{I}\Bigl( f_{Fusion}^{(i)}(\bm{x}_{p}) = y_{p} \Bigr) \Bigr],
\end{equation}
where $f_{Fusion}^{(i)}$ is the SVM classifier trained with the $i$-th fold fusion kernel $\bm{K}_{Fusion}^{(i)}$, $\mathcal{T}_{test}^{(i)}$ is the test index set of the $i$-th fold.

\subsection{NISQ Compatibility Analysis}
\label{sec:nisq}

We evaluate the feasibility of the QSVM-MHTK on NISQ hardware in terms of the following four aspects.

1) Qubit Economy: The quantum module with only 8 qubits eliminates extensive connectivity requirements, which is compatible with current superconducting and trapped-ion processors. 

2) Circuit Depth: The total depth of the binary tree entanglement circuit is approximately 7 (including the encoding layer), which can be executed within a typical decoherence time and effectively suppresses noise accumulation. Compared to conventional CNOT-gate entanglement structures arranged in cascaded linear topologies, the circuit depth is reduced by 36\%, and parallel CNOT operations further reduce the actual runtime.

3) Query Complexity: For $N$ training samples, the kernel matrix requires $O(N^2)$ fidelity evaluations. Each circuit involves only 8 qubits and enables efficient parallel evaluation on classical simulators or small-scale quantum devices. Compared to approaches that execute quantum circuits on a per-pixel basis, the number of circuit invocations is reduced by approximately 2 orders of magnitude.

4) Noise Robustness: The hybrid architecture intrinsically mitigates device noise since the fusion weights support dynamic adjustment. When the quantum module is affected by noise, the MHTK can still provide stable classification performance. Furthermore, the QK is employed solely for kernel matrix computations without requiring gradient calculations or parameter updates on the quantum device during training, which further reduces the reliance on the stability of the quantum hardware.

\section{Experiments}
\label{sec:experiments}

\subsection{Experiment Settings}

\begin{figure*}[!t]
\centering
\includegraphics[width=0.8\textwidth]{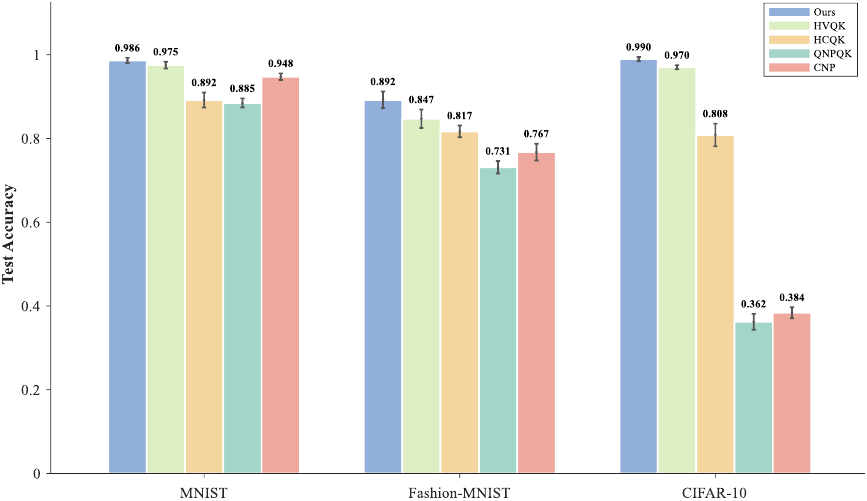}
\caption{Test accuracy comparisons across MNIST, Fashion-MNIST and CIFAR-10. Bars represent the mean accuracy over 5-fold cross-validation, and error bars show the standard deviation. QSVM-MHTK consistently attains the highest mean accuracy with the smallest standard deviation, whereas QNPQK and CNP exhibit severe performance degradation on CIFAR-10.}
\label{fig:accuracy}
\end{figure*}

All experiments are conducted on a Linux platform. The classical SVM module is implemented using the SVC class from Scikit-Learn~\cite{pedregosa2011scikit}, and the quantum circuit simulations are performed via the cuTensorNet backend~\cite{bayraktar2023cuquantum}.

We evaluate QSVM-MHTK on three standard benchmarks comprising MNIST~\cite{lecun1998gradient}, Fashion-MNIST~\cite{xiao2017fashion}, and CIFAR-10~\cite{krizhevsky2009learning}. All datasets are normalized by default. MNIST consists of 60,000 training and 10,000 test samples of handwritten digits (28$\times$28 grayscale, 10 classes). Fashion-MNIST contains 60,000 training and 10,000 test samples of clothing images (28$\times$28 grayscale, 10 classes). CIFAR-10 contains 50,000 training and 10,000 test samples of natural images (32$\times$32$\times$3 RGB, 10 classes). For all datasets, the DINOv3 ViT-L/16 model~\cite{simeoni2025dinov3} is employed to extract discriminative features. The extracted high-dimensional embeddings are subsequently compressed to 8 dimensions through PCA.

\begin{table}[ht]
\caption{Hyperparameter settings in our model.}
\label{tab:hyperparams}
\begin{center}
\renewcommand{\arraystretch}{1.6}
\begin{tabular}{cc}
\hline
\textbf{Hyperparameter} & \textbf{Value} \\
\hline
Cross-validation folds & 5 \\
Training samples per fold & 1,600 \\
Validation samples per fold & 400 \\
Random seed & 42 \\
Number of qubits & 8 \\
Feature extractor & DINOv3 ViT-L/16 \\
Dimensionality reduction & PCA \\
\hline
\end{tabular}
\par\vspace{-6pt}
\end{center}
\end{table}

The hyperparameter settings of our model are summarized in Table~\ref{tab:hyperparams}. We adopt stratified 5-fold cross-validation with 1,600 training samples and 400 validation samples per fold. The random seed is fixed at 42 for reproducibility. In image classification tasks, evaluation metrics include accuracy, precision, recall, area under the curve (AUC), and F1 score, which assess model performance from different perspectives.

\subsection{Overall Performance}

To comprehensively evaluate the classification capabilities of our model, we select four methods as comparison baselines, including Hybrid ViT-Quantum Kernel (HVQK)~\cite{ordonez2025embedding}, Hybrid CNN-Quantum Kernel (HCQK)~\cite{tan2019efficientnet}, Quantum NoPreprocessing and Quantum Kernel (QNPQK)~\cite{chen2025validating}, and Classical NoPreprocessing (CNP)~\cite{pedregosa2011scikit}. HVQK and HCQK employ quantum kernels based on ViT and CNN feature extractors, respectively. QNPQK applies a quantum kernel directly to raw pixels without any preprocessing, and CNP relies on a classical RBF kernel operating on raw features.

\begin{table*}[!t]
\centering
\caption{Test accuracy of all methods on three datasets. Mean $\pm$ std over 5-fold cross-validation.}
\label{tab:accuracy}
\renewcommand{\arraystretch}{1.6}
\setlength{\tabcolsep}{24pt}
\begin{tabular}{c c c c c c c}
\hline
\textbf{Model} & \textbf{MNIST} & \textbf{Fashion-MNIST} & \textbf{CIFAR-10} \\
\hline
CNP~\cite{pedregosa2011scikit} & 0.945 $\pm$ 0.007 & 0.782 $\pm$ 0.019 & 0.405 $\pm$ 0.012 \\
QNPQK~\cite{chen2025validating} & 0.882 $\pm$ 0.010 & 0.725 $\pm$ 0.048 & 0.362 $\pm$ 0.019 \\
HCQK~\cite{tan2019efficientnet} & 0.892 $\pm$ 0.018 & 0.817 $\pm$ 0.014 & 0.808 $\pm$ 0.027 \\
HVQK~\cite{ordonez2025embedding} & 0.976 $\pm$ 0.010 & 0.841 $\pm$ 0.019 & 0.970 $\pm$ 0.006 \\
\bf{Ours} & \bf{0.986 $\pm$ 0.005} & \bf{0.892 $\pm$ 0.018} & \bf{0.990 $\pm$ 0.004} \\
\hline
\end{tabular}
\par\vspace{6pt}
\parbox{\linewidth}{\small \textit{Note:} Our model performs an independent joint grid search within each fold over distance metrics, RBF bandwidth $\lambda$, and regularization $C$. Baselines use fixed $C=1.0$.}
\end{table*}

The quantitative results in Table~\ref{tab:accuracy} and the visual comparisons in Fig.~\ref{fig:accuracy} demonstrate that our model achieves the highest test accuracy on all three benchmark datasets. On MNIST, our method attains 98.6\%, surpassing HVQK and HCQK by 1.1\% and 9.4\%. On Fashion-MNIST, the accuracy reaches 89.2\% and exceeds HVQK by 5.1\%. Meanwhile, the accuracy of QNPQK drops to 72.5\%, indicating that pure QKs suffer significant deterioration in both accuracy and stability on moderately difficult datasets. On CIFAR-10, our model achieves 99.0\% while QNPQK and CNP fall to 36.2\% and 40.5\%. These results confirm that QSVM-MHTK maintains consistently high accuracy with minimal cross-validation variance across diverse visual classification tasks, thereby overcoming the sharp performance degradation exhibited by existing QK methods.

\begin{figure}[!b]
\centering
\includegraphics[width=\linewidth]{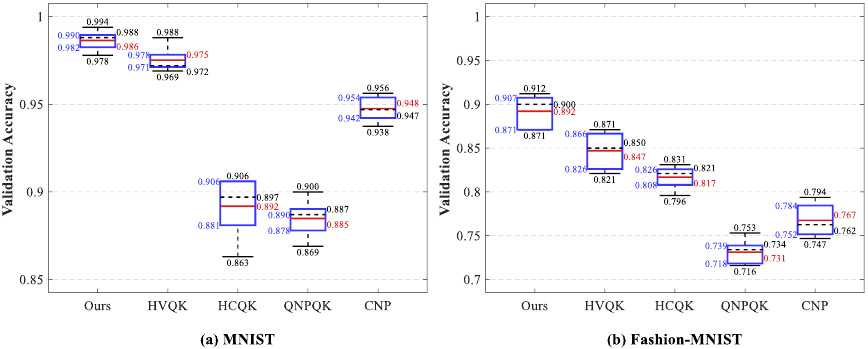}
\caption{5-fold cross-validation accuracy distributions on (a) MNIST and (b) Fashion-MNIST. The boxes represent the interquartile ranges, horizontal lines denote the medians, and whiskers extend to the minimum and maximum values. QSVM-MHTK exhibits the smallest spread, whereas QNPQK shows the largest dispersion.}
\label{fig:boxplot}
\end{figure}

Inspection of the 5-fold cross-validation distributions in Fig.~\ref{fig:boxplot} confirms the stability of QSVM-MHTK. The narrowest interquartile ranges on both MNIST and Fashion-MNIST indicate minimal sensitivity to train-validation splits. On MNIST, the interquartile range is confined to 0.982-0.990. Although Fashion-MNIST exhibits slightly wider dispersion, the mean accuracy of 0.892 remains markedly above those of the comparison models. By contrast, QNPQK displays the broadest spread on Fashion-MNIST, suggesting that the absence of effective preprocessing destabilizes kernel estimates in the presence of diverse textural patterns.

\begin{figure*}[!t]
\hspace{0.005\textwidth}
\begin{minipage}[t]{0.32\textwidth}
\centering
\includegraphics[height=5.3cm,keepaspectratio]{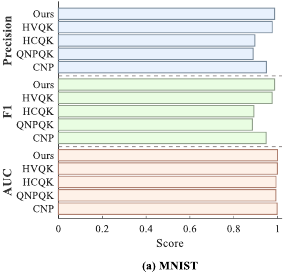}
\end{minipage}
\begin{minipage}[t]{0.32\textwidth}
\centering
\includegraphics[height=5.3cm,keepaspectratio]{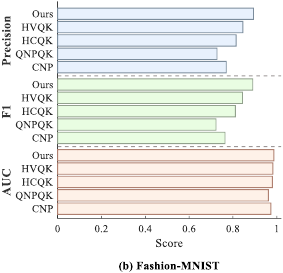}
\end{minipage}
\begin{minipage}[t]{0.32\textwidth}
\centering
\includegraphics[height=5.3cm,keepaspectratio]{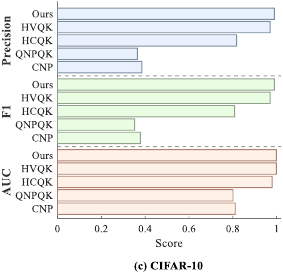}
\end{minipage}
\caption{Precision, F1-score, and AUC comparisons on (a) MNIST, (b) Fashion-MNIST, and (c) CIFAR-10. Each subgraph corresponds to one dataset, where larger areas indicate superior overall performance. QSVM-MHTK achieves the highest scores across all metrics, whereas QNPQK and CNP exhibit severe imbalance across metrics on CIFAR-10.}
\label{fig:metrics}
\end{figure*}

\begin{figure*}[!t]
\hspace{0.005\textwidth}
\begin{minipage}[t]{0.32\textwidth}
\includegraphics[height=5.9cm,keepaspectratio]{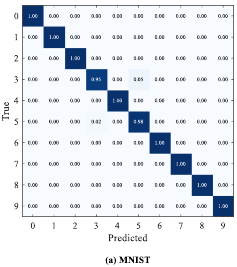}
\end{minipage}
\hspace{-0.015\textwidth} 
\begin{minipage}[t]{0.32\textwidth}
\includegraphics[height=5.9cm,keepaspectratio]{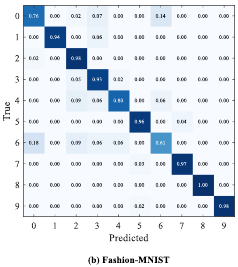}
\end{minipage}
\hspace{-0.015\textwidth} 
\begin{minipage}[t]{0.32\textwidth}
\includegraphics[height=5.9cm,keepaspectratio]{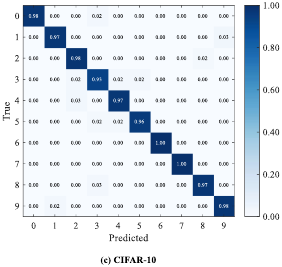}
\end{minipage}
\caption{Normalized confusion matrices of QSVM-MHTK on (a) MNIST, (b) Fashion-MNIST, and (c) CIFAR-10. Diagonal entries represent per-class recall and off-diagonal entries indicate misclassification rates. On MNIST, confusion is limited to visually similar digit pairs. On Fashion-MNIST, Shirt exhibits the most ambiguity, primarily misclassified as T-shirt and Pullover. On CIFAR-10, the matrix approaches the identity, with minor confusion among visually similar animals.}
\label{fig:confusion}
\end{figure*}

Beyond classification accuracy, discriminative behavior is further characterized via precision, F1-score, and AUC in Fig.~\ref{fig:metrics}. Our model consistently achieves the highest scores across all metrics on each dataset. Notably, on CIFAR-10, QNPQK and CNP yield precision and F1 below 0.35 while their AUC values remain above 0.80. This discrepancy indicates that AUC alone tends to overestimate the discriminative power of poorly-performing models in multi-class settings with per-class performance variation. By contrast, QSVM-MHTK maintains uniformly high scores, reflecting balanced and reliable category-level predictions.

\subsection{Per-Class Classification Capability}

To thoroughly examine the classification capability of our method at the category level, we conduct detailed analyses using confusion matrices, ROC curves, and PR curves on all three datasets.

The normalized confusion matrices in Fig.~\ref{fig:confusion} exhibit pronounced diagonal patterns. On MNIST, all ten digit classes attain near-perfect recall with the most notable ambiguity occurring between digits 3 and 5, consistent with their visual similarity. Fashion-MNIST presents more pronounced inter-category relationships. Upper-body garments exhibit the lowest recall of 0.61 with misclassifications predominantly directed toward T-shirt (0.18) and Pullover (0.09). This concentration arises from the shared silhouettes among these categories, which are distinguished primarily by fine-grained textural and structural details. Categories with structurally distinct shapes including Bag, Ankle boot, Sneaker, and Sandal achieve recall above 0.96. CIFAR-10 yields a matrix approaching the identity, where Frog and Horse attain perfect recall. The lowest recall is for Cat at 0.93, primarily misclassified as Bird, Deer, and Dog, all of which share similar morphological features and textures.

\begin{figure*}[!t]
\centering
\begin{minipage}[t]{0.32\textwidth}
\centering
\includegraphics[height=5.9cm,keepaspectratio]{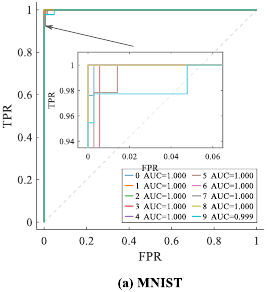}
\end{minipage}
\begin{minipage}[t]{0.32\textwidth}
\centering
\includegraphics[height=5.9cm,keepaspectratio]{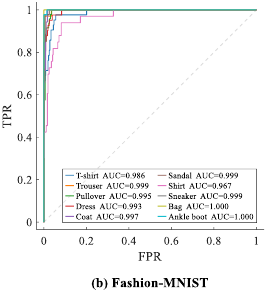}
\end{minipage}
\begin{minipage}[t]{0.32\textwidth}
\centering
\includegraphics[height=5.9cm,keepaspectratio]{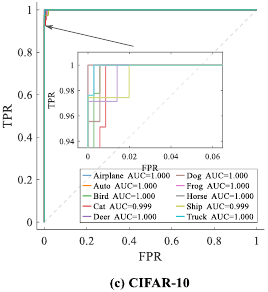}
\end{minipage}
\caption{Multi-class ROC curves of QSVM-MHTK on (a) MNIST, (b) Fashion-MNIST, and (c) CIFAR-10. Each line corresponds to one class and the bold line denotes the macro-average. On MNIST and CIFAR-10, all curves collapse toward the top-left corner with weighted-average AUC approaching 1.000. On Fashion-MNIST, greater dispersion is evident, where Shirt yields the lowest AUC (0.967). The gray diagonal indicates random guessing.}
\label{fig:roc}
\end{figure*}

Fig.~\ref{fig:roc} shows the multi-class ROC curves of our method on all three datasets. On MNIST and CIFAR-10, all per-class curves nearly overlap and cluster tightly at the top-left corner, with weighted-average AUCs approaching 1.000. On Fashion-MNIST, the curves exhibit greater separation, where the Shirt class achieves the lowest AUC of 0.967, corroborating the confusion matrix findings.

\begin{figure*}[!t]
\centering
\begin{minipage}[t]{0.32\textwidth}
\centering
\includegraphics[height=5.9cm,keepaspectratio]{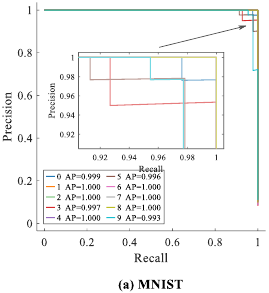}
\end{minipage}
\begin{minipage}[t]{0.32\textwidth}
\centering
\includegraphics[height=5.9cm,keepaspectratio]{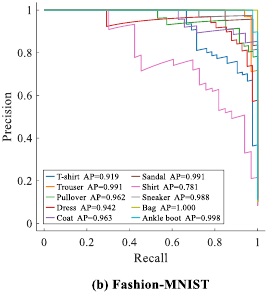}
\end{minipage}
\begin{minipage}[t]{0.32\textwidth}
\centering
\includegraphics[height=5.9cm,keepaspectratio]{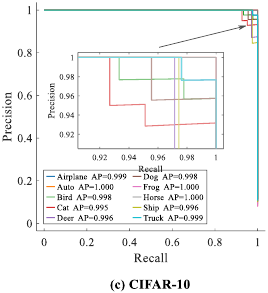}
\end{minipage}
\caption{Precision-recall curves of QSVM-MHTK on (a) MNIST, (b) Fashion-MNIST, and (c) CIFAR-10. On MNIST, the average precision (AP) ranges from 0.993 to 1.000. Fashion-MNIST exhibits greater dispersion, where Shirt drops to an AP of 0.781 despite its ROC AUCs of 0.967, underscoring the sensitivity of PR metrics to class ambiguity. On CIFAR-10, all categories achieve AP $>$ 0.995.}
\label{fig:pr}
\end{figure*}

\begin{table*}[!t]
\centering
\caption{Training time comparisons of different methods on three datasets (seconds).}
\label{tab:time}
\renewcommand{\arraystretch}{1.6}
\setlength{\tabcolsep}{15pt}
\begin{tabular}{c c c c c}
\hline
\textbf{Dataset} & \textbf{QNPQK} & \textbf{HCQK} & \textbf{HVQK} & \textbf{Ours} \\
\hline
MNIST & 4492.20 $\pm$ 39.29 & 2951.59 $\pm$ 36.98 & 3939.40 $\pm$ 24.48 & \bf{2329.24 $\pm$ 24.42} \\
Fashion-MNIST & 4456.29 $\pm$ 32.99 & 2937.06 $\pm$ 39.83 & 3859.31 $\pm$ 20.66 & \bf{2330.78 $\pm$ 27.30} \\
CIFAR-10 & 2990.19 $\pm$ 38.33 & 2749.79 $\pm$ 44.19 & 5574.08 $\pm$ 56.15 & \bf{2169.42 $\pm$ 26.13} \\
\hline
\end{tabular}
\par\vspace{6pt}
\parbox{\textwidth}{\small \textit{Note:} CNP is excluded as it does not involve quantum computation. Values are mean $\pm$ std over 5 folds.}
\end{table*}

The precision-recall curves of our model are illustrated in Fig.~\ref{fig:pr}. On MNIST, ten curves cluster tightly in the top-right corner, with the average precision (AP) ranging from 0.993 to 1.000. On Fashion-MNIST, the curves show significant separation. The Shirt class achieves an AP of merely 0.781, lower than its ROC AUC of 0.967. This discrepancy indicates the higher sensitivity of PR metrics to class ambiguity and the inherent difficulty of distinguishing the Shirt category. On CIFAR-10, all AP values exceed 0.995, where the Cat class yields the lowest AP at 0.995.

\begin{figure*}[!t]
\centering
\begin{minipage}[t]{0.32\textwidth}
\centering
\includegraphics[height=11.8cm,keepaspectratio]{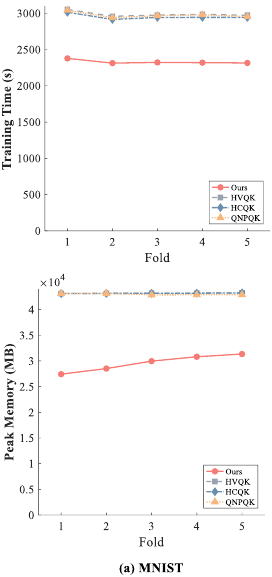}
\end{minipage}
\begin{minipage}[t]{0.32\textwidth}
\centering
\includegraphics[height=11.8cm,keepaspectratio]{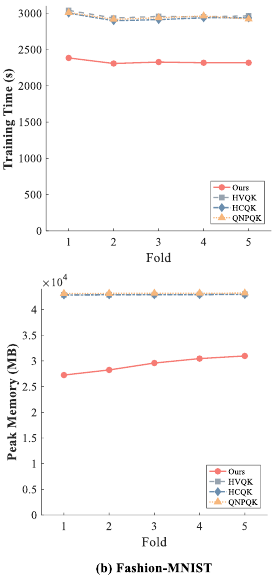}
\end{minipage}
\begin{minipage}[t]{0.32\textwidth}
\centering
\includegraphics[height=11.8cm,keepaspectratio]{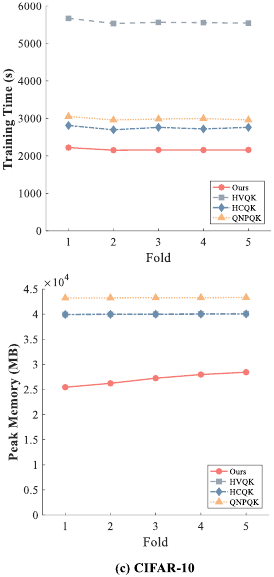}
\end{minipage}
\caption{Per-fold training time and peak memory consumption on MNIST, Fashion-MNIST, and CIFAR-10. QSVM-MHTK exhibits the smallest temporal variance and the lowest memory footprint across all folds. Baselines display higher resource usage with less stable fold-to-fold behavior.}
\label{fig:time_memory}
\end{figure*}

\subsection{Training Efficiency and Resource Consumption}

In addition to classification accuracy, we evaluate the practical deployment potential by comparing training efficiency and memory consumption across all methods. These metrics are particularly important in the context of NISQ devices where the computational resources are constrained.

Table~\ref{tab:time} reports the wall-clock training durations. Our model attains the shortest latency on every benchmark, with training times within 162 s across datasets and a standard deviation below 27 s in five-folds. Such insensitivity to data complexity stems from the lightweight 8-qubit circuit and global feature-level encoding. By contrast, HVQK shows a sharp increase in runtime on CIFAR-10 of 5,574.08 s, which is approximately 2.5$\times$ the proposed latency. This increase likely arises from the higher ViT embedding dimension, which amplifies quantum kernel overhead. QNPQK shows the opposite trend, with training time decreasing from 4,492.20 s on MNIST to 2,990.19 s on CIFAR-10, possibly due to a reduction in the effective number of training samples resulting from class-balanced sampling. Nevertheless, QNPQK remains substantially slower than our model on all datasets.

\begin{figure*}[!t]
\centering
\begin{minipage}[t]{0.32\textwidth}
\centering
\includegraphics[height=5.8cm,keepaspectratio]{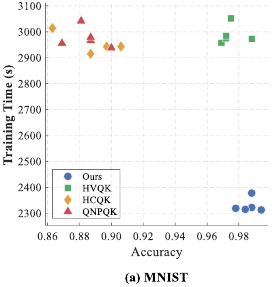}
\end{minipage}
\begin{minipage}[t]{0.32\textwidth}
\centering
\includegraphics[height=5.8cm,keepaspectratio]{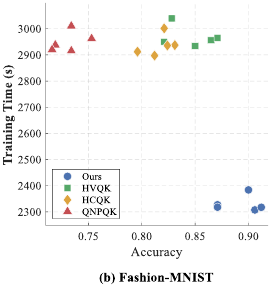}
\end{minipage}
\begin{minipage}[t]{0.32\textwidth}
\centering
\includegraphics[height=5.8cm,keepaspectratio]{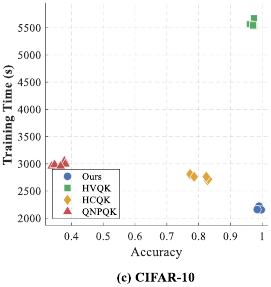}
\end{minipage}
\caption{Accuracy-efficiency trade-off scatter plot. Each point represents one fold. QSVM-MHTK consistently occupies the bottom-right region. HVQK achieves competitive accuracy on CIFAR-10 but at substantially higher cost. QNPQK and CNP cluster in the top-left.}
\label{fig:scatter}
\end{figure*}

Per-fold dynamics and memory profiles are visualized in Fig.~\ref{fig:time_memory}. Our model exhibits near-horizontal training curves with fold-to-fold fluctuations under 70 s, whereas baselines display greater volatility. Memory consumption for HVQK, HCQK, and QNPQK remains stable at approximately 42,800--43,300~MB. QSVM-MHTK shows a gradual increase from approximately 25,400--27,400~MB in the first fold to 28,400--31,400~MB in the fifth fold, likely attributable to progressive kernel matrix caching. Despite this monotonic increase, peak memory remains 11,600-12,000~MB below the baselines.

To provide a comprehensive view of the trade-off between classification accuracy and computational cost, Fig.~\ref{fig:scatter} depicts the joint distribution of test accuracy and training time for all methods across all folds. Our model consistently occupies the bottom-right position (high accuracy, low time) across all three datasets. On CIFAR-10, HVQK achieves competitive accuracy (97.0\%) but requires nearly 2.5$\times$ the training time of QSVM-MHTK. QNPQK underperforms in both accuracy and efficiency, residing in the top-left region.

\subsection{Quantum Resource Comparison}

Table~\ref{tab:quantum_resources} compares four methods in terms of number of qubits, circuit depth, and depth complexity. The three QK methods (QNPQK, HCQK, and HVQK) all employ 16 qubits with a circuit depth of 19 layers and a depth complexity of $O(n)$, where the CNOT gates scale linearly in a serial manner with the number of qubits. CNP is a purely classical method and does not involve quantum computational resources.

\begin{table}[!t]
\centering
\caption{comparisons of qubit counts, circuit depths, and depth complexities across methods.}
\label{tab:quantum_resources}
\renewcommand{\arraystretch}{1.6}
\begin{tabular}{c c c c}
\hline
\textbf{Model} & \textbf{Qubits} & \textbf{Circuit Depth} & \textbf{CNOT Complexity} \\
\hline
QNPQK  & 16 & 19  & $O(n)$ \\
HCQK  & 16 & 19  & $O(n)$ \\
HVQK  & 16 & 19  & $O(n)$ \\
$\textbf{Ours}$   & $\textbf{8}$  & $\textbf{7}$   & $\bm{O(\log n)}$ \\
\hline
\end{tabular}
\par\vspace{6pt}
\parbox{\columnwidth}{\small \textit{Note:} CNP is a purely classical method and does not involve quantum computational resources.}
\end{table}

Our model requires only 8 qubits, which represents a 50\% reduction compared to the three quantum baseline methods. This reduction stems from the binary-tree entanglement topology, which restructures the linear chain of CNOT gates into a three-layer binary-tree architecture. In this design, the first layer comprises 4 parallel CNOT gate pairs, the second layer comprises 2 parallel CNOT gate pairs, and the third layer comprises a single root-node CNOT operation. Consequently, the circuit depth is compressed from 19 layers to 7 layers, and the depth complexity is decreased from $O(n)$ to $O(\log n)$. This design reduces both the qubit resource requirements and the circuit depth while preserving global entanglement expressiveness, rendering it highly compatible with the constraints of current NISQ devices.

\subsection{Discussion and Summary}

We evaluate QSVM-MHTK on MNIST, Fashion-MNIST, and CIFAR-10 against four baselines (HVQK, HCQK, QNPQK, and CNP). All experiments use 5-fold stratified cross-validation with a fixed random seed of 42. Each fold contains 1,600 training samples and 400 validation samples.

Our model achieves the highest accuracy on all three datasets. On MNIST, it reaches 98.6\% ± 0.5\%, outperforming QNPQK by 10.4\%. On Fashion-MNIST, it scores 89.2\% ± 2.0\%, representing a 16.7\% gain over QNPQK. On CIFAR-10, it attains 99.0\% ± 0.5\%, a 62.8\% improvement over QNPQK. The rankings for weighted accuracy, weighted F1, and weighted AUC are consistent with the accuracy rankings across all datasets.

Confusion matrix analysis reveals that misclassifications are concentrated among visually similar categories, reflecting structurally meaningful error patterns. ROC and PR curve analyses further demonstrate strong discriminative performance even for challenging categories, with AUC values exceeding 0.96 and AP values surpassing 0.78 across all classes and datasets.

In terms of training efficiency, our method reduces training time by 48.1\% on MNIST, 47.7\% on Fashion-MNIST, and 61.1\% on CIFAR-10 compared to the most efficient baseline. Compared to QNPQK, memory usage is reduced by 32.9\%, 33.5\%, and 37.4\% on the three datasets, respectively. These efficiency gains stem from our lightweight binary entanglement circuit design and the strategic use of global feature-level quantum processing, which avoids the pixel-level circuit evaluations required by alternative approaches.

Collectively, the results demonstrate robust cross-domain generalization, from low-complexity grayscale digits to high-complexity natural color imagery. QSVM-MHTK may serve as a practical solution for NISQ-constrained quantum-enhanced image classification owing to its high prediction accuracy, low resource consumption, and stable cross-validation performance.

\section{Conclusion}
\label{sec:conclusion}

This paper proposed a QSVM-MHTK to address the limited expressiveness of single-kernel SVM and excessive circuit depth of existing QSVM. QSVM-MHTK constructs a classical MHTK and designs the QK generated by lightweight binary tree entanglement circuits, and fuses them through an adaptive weighted averaging strategy. This enhances the hierarchical feature extraction and reduces circuit depth from $O(n)$ to $O(\log n)$, thereby improving both classification accuracies and computational efficiencies. We will deploy QSVM-MHTK on NISQ devices under realistic noise conditions and explore nonlinear dimension reduction methods such as Graph PCA, as well as more flexible kernel fusion mechanisms, to further enhance model applicability.

\bibliographystyle{IEEEtran}
\bibliography{references}
\end{document}